\documentclass[journal]{IEEEtran}
\usepackage[T1]{fontenc}
\usepackage[utf8]{inputenc}
\usepackage{amsmath,amssymb}
\usepackage{graphicx}
\usepackage{booktabs,array}
\usepackage[hyphens]{url}
\usepackage[table]{xcolor}
\definecolor{rowshade}{gray}{0.91}
\usepackage[colorlinks=true,linkcolor=black,urlcolor=black,citecolor=black]{hyperref}
\DeclareMathOperator*{\argmax}{arg\,max}
\begin{document}
\title{Session Identity Dominates Retrieval Neighbourhoods in Retrieval-Augmented Personalisation for Cross-Session EEG Workload Detection}
\author{Chandan~Das, Johnny~Kwok-Wai~Wong, and~Sai~Ho~Ling%
\thanks{C. Das, J. K.-W. Wong and S. H. Ling are with the University of Technology Sydney, Sydney, NSW, Australia.}%
\thanks{This work has been submitted to the IEEE for possible publication. Copyright may be transferred without notice, after which this version may no longer be accessible.}}
\maketitle
\begin{abstract}
Passive brain--computer interfaces for mental workload often lose accuracy when a classifier calibrated in one session is reused days later. Retrieval-augmented personalisation keeps the model frozen and uses labels from a user's most similar past electroencephalographic epochs to adjust each prediction. This requires neighbours to share the query's workload level and reliable stored labels. We evaluated this on the single-session STEW (47 participants) and COG-BCI datasets (27 participants, three weekly sessions), using frozen LaBraM and REVE foundation-model embeddings and log band power. Within a session, true-labelled stores improved accuracy by 7--22 percentage points on STEW and COG-BCI N-back, whereas self-labelled stores gained at most about two points on STEW. Across sessions, a registered test on seven unseen participants was inconclusive. In all 27 participants, 20 of whom informed development, a true-labelled store from earlier sessions changed three-level N-back task-demand accuracy by $-$0.4 to +2.4 points. One-sided upper bounds were below a post hoc five-point margin, narrowly for band power, but only REVE's was also below two and three points. Earlier-session neighbours matched the query's task-demand level slightly above chance (0.35--0.39 versus 0.33). When the query's own session was in the store, it supplied 19\,\% of entries but 33--84\,\% of retrieved neighbours. Of four session-alignment methods, only centring and CORAL clearly reduced this bias. After alignment, only spectral and covariance features showed N-back oracle-retrieval gains with 95\,\% confidence intervals above zero. For the representations examined, cross-session retrieval requires a similarity space in which workload, not recording session, determines neighbourhoods.
\end{abstract}
\begin{IEEEkeywords}
Passive brain--computer interface, mental workload, EEG foundation models, cross-session generalisation, retrieval-augmented personalisation.
\end{IEEEkeywords}
\section{Introduction}
\IEEEPARstart{P}{assive} brain--computer interfaces (pBCIs) estimate a user's mental workload continuously during natural task performance, for example in aviation, air-traffic control and surgery. Cross-session estimation of cognitive state is a reliability requirement for adaptive cognitive systems. A system that adapts task demands, feedback or automation to its user must base each adaptation on an estimate that remains valid on every occasion of use, not only in the session in which it was calibrated. Yet most EEG workload studies evaluate performance within a single recording session \cite{roy2022,kingphai2025}, and random train--test splits within a session can overestimate practical performance because temporally correlated epochs fall into both sets \cite{pusica2025}.

Across sessions, performance degrades. In the first passive-BCI competition on cross-session workload estimation, the best system reached 54\,\% accuracy in a three-class task, and one third of the submitted methods performed at chance \cite{roy2022}. Reviews of EEG foundation models identify this intra-subject, cross-session non-stationarity as unresolved \cite{kuruppu2025,portmann2026}. Existing remedies need resources a passive system lacks. Recalibration needs new labels, and supervised fine-tuning requires labels and on-device optimisation. Label-free alignment, such as Euclidean alignment \cite{he2020}, Riemannian re-centring \cite{zanini2018} and CORAL \cite{sun2016}, avoids labels but needs data from the new session.

A deployed pBCI does, however, accumulate one resource without user effort, namely its user's past EEG epochs and the predictions assigned to them. Retrieval-augmented personalisation uses this history without updating the model. Following the retrieval-augmented pattern used to ground fixed language models in external knowledge \cite{lewis2020}, a per-user store holds past epochs as embeddings with labels, and the labels of the stored epochs nearest to a new epoch adjust a population classifier's prediction. The closest prior work, on wearable stress detection \cite{simon2026}, was evaluated on single-session data. The approach rests on two assumptions. The stored labels must be correct, although in deployment they are the system's own predictions, so results with true labels are an optimistic reference. And proximity in the representation must reflect workload. The second assumption is critical across sessions. Frozen foundation models are pretrained with self-supervised objectives, and their embeddings can retain strong recording- and source-related information \cite{zare2026}. If session properties dominate the neighbourhoods, a new epoch retrieves epochs that resemble its recording conditions rather than its workload level. Single-session data cannot test this, because recording conditions are either shared by all epochs or, as in STEW, coincide with the label.

This study therefore treats retrieval-augmented personalisation as an empirical question. \textbf{RQ1} asks what explains a within-session retrieval gain (temporal proximity, participant identity, label availability or workload-related similarity) and whether it survives when the store is labelled by the system's own predictions. \textbf{RQ2}, the central question, asks whether a store built from a participant's earlier sessions improves workload classification a week later, and whether nearby epochs share workload level or recording session. That EEG distributions shift between sessions is well established, and this study does not set out to show it again. The open question is what that shift does to retrieval from a user's own labelled history. The contributions are threefold. First, we quantify how strongly recording session, rather than workload level, organises the neighbourhoods on which retrieval depends. Second, we show that even correct labels from a user's earlier sessions do not reliably improve N-back classification a week later in the full sample, while a registered test on seven unseen participants was inconclusive. Third, we show that removing session offsets is not sufficient for the two foundation models examined, whose earlier-session neighbours still match the workload level only near chance. Within session, a negative-control protocol \cite{zare2026} extended to the within-subject case separates stores with true labels from self-labelled stores. The underlying question concerns representation, namely whether frozen representations of brain activity encode cognitive state stably across occasions, which any adaptive cognitive system that reuses a user's history depends on.

\section{Related Work}
\textit{Calibration, adaptation and alignment.} Session-specific calibration remains the standard response to EEG non-stationarity. Alignment needs no labels. It also changes the distances on which retrieval depends, so Section~\ref{sec:align} compares retrieval with four alignment families under one protocol, both as baselines and as steps before retrieval. On COG-BCI, Demirezen et al. \cite{demirezen2026} found that unsupervised optimal transport raised subject-specific three-class MATB accuracy across sessions from 44.1 to 50.5\,\%, whereas CORAL fell below the unadapted classifier. Target-session early stopping \cite{abinaya2026}, which selects the training stopping point on 50 labelled epochs from the new session, raised binary cross-session accuracy by 2.7 to 4.4 points on COG-BCI and Neuro2021. For motor imagery, Tao and Chen \cite{tao2026} found that personal adapters fitted to a frozen foundation model on one day continued to improve performance on a second day for REVE and LaBraM, but not for CBraMod. Their results suggest that some user-specific information captured by personal adapters can persist across sessions, although the extent of this carry-over depends on the model and evaluation setting. Such method-improvement studies ask how far a classifier can be adapted. The present study asks the diagnostic question of whether a user's historical epochs carry workload information across sessions at all. Table~\ref{tab:approaches} summarises the approach families against the constraints of passive use.

\begin{table}[!t]
\centering
\footnotesize
\setlength{\tabcolsep}{3pt}
\caption{Cross-session approaches, their deployment requirements and their limitations for passive BCI. Retrieval-augmented personalisation is the approach evaluated here.}\label{tab:approaches}
\begin{tabular}{>{\raggedright\arraybackslash}p{0.25\linewidth}>{\raggedright\arraybackslash}p{0.31\linewidth}>{\raggedright\arraybackslash}p{0.36\linewidth}}
\toprule
\textbf{Approach} & \textbf{Requirement at deployment} & \textbf{Limitation for passive cross-session use} \\
\midrule
Session calibration & Labelled block and retraining each session & Needs the labels passive systems avoid requesting \\\addlinespace[4pt]
\rowcolor{rowshade}Fine-tuning, online adaptation & Labels or none, plus gradient updates and a validation signal & Unlabelled or wrongly labelled updates can drift undetected \\\addlinespace[4pt]
Distribution alignment & Unlabelled data from the new session & Treats session variation as nuisance and does not, by itself, exploit an individual's labelled history \\\addlinespace[4pt]
\rowcolor{rowshade}Frozen foundation-model embedding & No adaptation & Does not personalise to the individual, and similarity may reflect recording rather than workload \\\addlinespace[4pt]
Retrieval-augmented personalisation & Per-user store and nearest-neighbour retrieval & Helps only if neighbourhoods stay informative about workload across sessions and stored labels are reliable \\
\bottomrule
\end{tabular}
\end{table}

\textit{Frozen EEG foundation models.} LaBraM tokenises multichannel EEG into 200-sample patches and pretrains a transformer by masked-token prediction on about 2,500~h of EEG \cite{jiang2024}. REVE uses a four-dimensional positional encoding that supports arbitrary montages and was pretrained on about 60,000~h \cite{elouahidi2025}. Zare \cite{zare2026} found that five pretrained EEG encoders (REVE, BIOT, CBraMod \cite{wang2025}, EEGMamba and LaBraM) support near-perfect linear decoding of clinical-cohort membership from frozen embeddings, and proposed negative controls that include stronger handcrafted comparators, matched randomly initialised architectures and label permutation. We adopt these controls and extend them to the within-subject setting. Recent audits show that frozen EEG foundation-model embeddings are organised strongly by person. Across three models and four datasets, the share of embedding variance explained by subject identity was 13 to 89 times that of a random null \cite{lin2026}, and nearest neighbours shared the subject more often than the task state \cite{madapura2026}. We ask the corresponding question within one person, namely whether neighbours follow the recording session or the workload level, and what this does to retrieval. For cognitive load, foundation-model embeddings have been evaluated across participants \cite{shama2026}, but not, to our knowledge, for retrieval across sessions. Log band power is included as a comparator because classical features remain competitive on small, noisy EEG datasets \cite{paredes2025} and frontal theta and parietal alpha track working-memory load \cite{gevins2003,brouwer2012}.

\textit{Retrieval-augmented personalisation.} Simon and Chetouani \cite{simon2026} retrieved similar windows from a user's unlabelled history using frozen time-series foundation-model embeddings, pooled them with a set transformer and conditioned a classifier through feature-wise linear modulation. On the single-session WESAD dataset they reported a 3.9-point gain in three-class stress detection under leave-one-subject-out evaluation. Our study differs in modality and mechanism, using retrieved labels as a $k$-nearest-neighbour prior on EEG, and it tests the cross-session condition that single-session evaluation leaves open.

\section{Methods}
\subsection{Datasets}\label{sec:data}
STEW \cite{lim2018} contains 48 participants recorded with a 14-channel Emotiv EPOC at 128~Hz during 2.5~min of rest and 2.5~min of SIMKAP multitasking, a binary single-session setting. COG-BCI \cite{hinss2023} contains 29 participant IDs recorded in three sessions a week apart with a 64-channel actiCAP at 500~Hz. Each session includes three-level N-back, three-level MATB-II and resting blocks. N-back is the primary task, because the same participants perform the same levels in separate recordings. MATB levels differ in the number and type of active subtasks as well as in pace, so its label is a joint manipulation of workload and task configuration and is analysed as exploratory. Both are public, de-identified datasets collected with ethics approval and informed consent \cite{lim2018,hinss2023}. This secondary analysis recruited no new participants and did not require institutional ethics review. In both datasets, the labels are task-demand levels. On COG-BCI, rated mental effort increased with difficulty for both tasks \cite{hinss2023}, but per-block ratings were not analysed. Throughout, ``workload level'' therefore denotes this task-demand label, not an independently measured workload.

COG-BCI version~1 contains duplicated recordings, with nine IDs sharing all 36 data files with another ID and two sharing one session. Data problems in the early release were also reported independently \cite{lasko2024}. We use version~4 and, where two IDs share any file, keep the lower ID, a rule fixed before any version-4 data were opened. This leaves 27 unique participants (IDs 1--26 and 29), each with three sessions. File-level hashes are in Supplementary Section S-I and Table S16.

\subsection{Retrieval architecture}
\begin{figure*}[!t]
\centering
\includegraphics[width=0.824\textwidth]{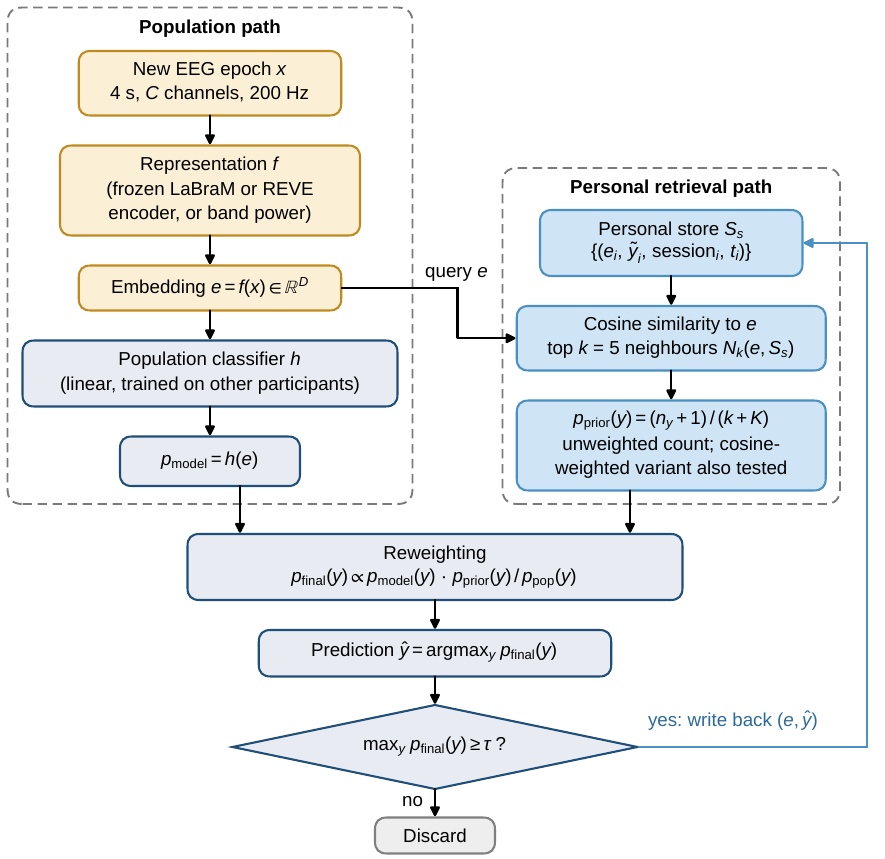}
\caption{Retrieval-augmented architecture evaluated in this study. On the left, the frozen representation $f$ and population classifier $h$ produce $p_{\mathrm{model}}$. On the right, a participant-specific store produces $p_{\mathrm{prior}}$, which reweights $p_{\mathrm{model}}$ to give $p_{\mathrm{final}}$. In the deployment loop, sufficiently confident final predictions are written back to the store.}
\label{fig:arch}
\end{figure*}
Fig.~\ref{fig:arch} shows the architecture. A 4-s EEG epoch $x$ from $C$ channels at 200~Hz is mapped by a frozen representation $f$ to an embedding $e = f(x) \in \mathbb{R}^{D}$. A linear population classifier $h$, trained on other participants and temperature-scaled on held-out training epochs (Supplementary Section S-II), gives $p_{\mathrm{model}} = h(e)$ over $K$ workload classes ($K$ = 2 on STEW, 3 on COG-BCI). Each participant $s$ has a store
\begin{equation}
S_{s} = \{(e_{i}, \tilde{y}_{i}, \mathrm{session}_{i}, t_{i}) : i = 1, \dots, N_{s}\},
\end{equation}
where $\tilde{y}_{i}$ is the stored label. Stored embeddings are ranked by cosine similarity to the query, and the labels of the top $k$ = 5 neighbours (not tuned, $k$ = 1--50 in Supplementary Table S7) define a Laplace-smoothed prior
\begin{equation}
p_{\mathrm{prior}}(y) = \frac{n_{y} + 1}{k + K},
\end{equation}
where $n_{y}$ counts neighbours with label $y$. The prediction is
\begin{equation}
\hat{y} = \argmax_{y} \frac{p_{\mathrm{model}}(y)\, p_{\mathrm{prior}}(y) / p_{\mathrm{pop}}(y)}{\sum_{c} p_{\mathrm{model}}(c)\, p_{\mathrm{prior}}(c) / p_{\mathrm{pop}}(c)},
\end{equation}
with $p_{\mathrm{pop}}$ the class prevalence in the head's training set. Retrieval therefore reweights, rather than replaces, the population prediction. In deployment, an epoch and its predicted label are written to the store when $\max_{y} p_{\mathrm{final}}(y) \geq \tau$. No parameters are updated after deployment.

\subsection{Store-label conditions}
In the \textit{oracle} condition the store carries the true labels, that is, the workload level recorded for each task condition. This provides an optimistic reference under perfect stored-label accuracy, allowing the limitations of neighbourhood structure and retrieval fusion to be examined independently of stored-label errors. In the \textit{predicted-label} condition each prospective store epoch is labelled by the population head, $\tilde{y}_{i} = \argmax_{y} h(e_{i})_{y}$, and kept only if $\max_{y} h(e_{i})_{y} \geq \tau$. This single-pass approximation is optimistic, because early retrieval errors cannot contaminate later labels. The full sequential write-back loop is simulated separately (Section~\ref{sec:align}).

\subsection{Representations and preprocessing}
Three representations were evaluated on both datasets. Frozen LaBraM-base (5.8\,M parameters) gives the final normalised CLS token ($D$ = 200). Frozen REVE-base (69\,M parameters) gives the mean of final-layer tokens ($D$ = 512), with per-channel z-scored inputs. Log band power is the log Welch power \cite{welch1967} in five bands (delta to gamma, 0.5--45~Hz) for every channel (70 features on STEW, 305 on COG-BCI). Band power has no learned parameters, so it tests whether session-related similarity is specific to foundation models or already present in the signal. On STEW, a randomly initialised LaBraM with identical architecture and untrained weights is a matched reference, so any advantage of pretrained LaBraM over it is attributable to pretraining. LaBraM and REVE embeddings were standardised with training-participant statistics, and band power was standardised on COG-BCI. REVE was pretrained with per-recording rather than per-epoch normalisation, and the effect of this difference was not evaluated. Neither STEW nor COG-BCI is among the published pretraining data of either model. All data were band-pass filtered (0.5--45~Hz), notch-filtered at 50~Hz, resampled to 200~Hz as LaBraM's 200-sample patches require, trimmed by 15~s per block and cut into non-overlapping 4-s epochs, without re-referencing or artefact rejection. COG-BCI used 61 EEG channels, giving about 75 epochs per N-back level and 67 per MATB level in each session, and STEW gave 60 epochs per participant.

\subsection{Evaluation and statistical analysis}\label{sec:stats}
Splits were at the participant level. On STEW, 20 random splits held out 14 of 48 participants. On COG-BCI, the 27 participants were divided into three folds of nine, repeated with seven permutations (21 splits), so every participant was tested seven times. Standardisation, head training and temperature scaling used training participants only. Within-session analyses split each participant's session (STEW, or COG-BCI session~3) into a store half and a query half. Cross-session analyses used sessions 1 and 2 as the store and session-3 epochs as queries. Each arm (Table~\ref{tab:arms}) was compared with the population head alone on identical query epochs. Accuracy was averaged per unique participant over the splits in which they were tested (47 on STEW, because one participant was never drawn, and 27 on COG-BCI). For the predicted-label store, $\tau$ was chosen by cross-fitting. Test participants were split into halves, the threshold maximising accuracy on one half was applied to the other, and the roles were swapped (``nested $\tau$''). This uses labels of the other evaluation participants, though never a participant's own, so if anything it favours that store.

For participant $i$, the paired effect of an arm is $d_{i} = \mathrm{Acc}_{i,\mathrm{arm}} - \mathrm{Acc}_{i,\mathrm{baseline}}$, and the estimand is the mean $\hat{\Delta}$ over participants. Effects are reported with 95\,\% bootstrap confidence intervals over participants and sign-flip permutation $p$-values. Effects are written as $\Delta$ [lower, upper], where the brackets give the 95\,\% bootstrap confidence interval over participants. Hodges--Lehmann estimates and Wilcoxon signed-rank tests agree with the primary analysis for the main comparisons but not for every exploratory one, which are therefore interpreted descriptively.

The primary analysis tests whether cross-session oracle retrieval on N-back reaches a practically useful gain, $H_{0}\colon \Delta \geq 0.05$ versus $H_{1}\colon \Delta < 0.05$, by a one-sided sign-flip test on $d_{i} - 0.05$ with Holm correction across the three representations, reporting one-sided 95\,\% upper bounds. We set the margin at five percentage points, which corresponds to one additional correct 4-s epoch in every 20, or about one per 80\,s of monitoring. This is a judgement about when a gain would repay the cost of labels and a personal store, not a value from a deployment study. For scale, five points lies below the one-week loss of the calibrated REVE and band-power classifiers and below every within-session oracle gain on STEW and on N-back, the primary task. The exception is MATB, where LaBraM and REVE gained only 2.8 and 3.9 points. The threshold was fixed after results from the first 20 COG-BCI IDs had been seen and was then tested on held-out IDs in two registered analyses. The first (C1, \url{https://osf.io/2ravh}) is uninformative, because five of its nine version-1 test IDs duplicate training recordings. The second (C1b, \url{https://osf.io/t8xnf}, registered before any version-4 data were extracted) applies the same test to the seven participants whose version-4 recordings were used in no earlier analysis (IDs 18--24), with the head trained on the other 20 participants over 20 seeds. With seven participants the smallest attainable $p$ is 0.008. The same test was applied to all 27 participants as a registered full-sample analysis. Because 20 participants informed development, this analysis does not constitute independent confirmation. Because the margin was post hoc, the tests were repeated at margins of two, three and seven points as an exploratory sensitivity analysis. All other comparisons are exploratory, with unadjusted two-sided $p$-values.

\begin{table}[!t]
\centering
\footnotesize
\setlength{\tabcolsep}{3pt}
\caption{Evaluation arms. Only the store changes between arms.}\label{tab:arms}
\begin{tabular}{>{\raggedright\arraybackslash}p{0.30\linewidth}>{\raggedright\arraybackslash}p{0.30\linewidth}>{\raggedright\arraybackslash}p{0.32\linewidth}}
\toprule
\textbf{Arm} & \textbf{Store} & \textbf{Question} \\
\midrule
Baseline & None & Population performance \\
\rowcolor{rowshade}Within-session oracle & Other half of the query session, true labels & Same-session oracle reference \\
Cross-session oracle & Sessions 1 and 2, true labels & Do earlier-session labels help? \\
\rowcolor{rowshade}Predicted-label store & As above, confident population predictions & Deployable design, $\tau$ cross-fitted \\
Permuted labels & Labels shuffled within participant or session & Is embedding--label correspondence needed? \\
\rowcolor{rowshade}Other-participant or population store & Other participants' epochs & Is the effect participant-specific? \\
\bottomrule
\end{tabular}
\end{table}

\textit{Controls and neighbourhood diagnostics.} On STEW, a block split with a swept temporal gap tests whether gains need adjacent epochs, and a pseudo-half control asks whether retrieval separates the first and second halves of one recording, which would indicate within-recording drift. On COG-BCI, two diagnostics measure what retrieval returns. Pairwise cosine similarities compare same-label epochs from different sessions with different-label epochs, and same-session with cross-session pairs at a fixed label. A neighbour-composition diagnostic uses a mixed store holding the query session's other half together with sessions 1 and 2, and reports (i) the share of top-5 neighbours drawn from the query session relative to its share of the store and (ii) the share of cross-session neighbours that match the query's workload label.

\section{Within-Session Retrieval}\label{sec:stew}
On STEW, a store with the participant's own true labels improved accuracy for every representation (Table~\ref{tab:stew}), from +0.067 for REVE (0.815 to 0.882) to +0.115 for standardised LaBraM (0.678 to 0.793), with +0.085 for random-init LaBraM and +0.110 for band power. The gain survived a temporally disjoint store and query (+0.059 to +0.103), and for raw LaBraM it changed only from +0.127 to +0.107 as the exclusion gap grew from 0 to 40~s, so it is not explained by adjacent epochs. It depended on the participant's own embedding--label pairing, because permuted labels reduced accuracy below baseline for every representation and other-participant and population stores gave no benefit. The pseudo-half control was negligible for both LaBraM variants but +0.030 for REVE and +0.075 for band power, so band power carries within-recording drift and its block-split estimate is the relevant one. These controls show that the gain needs the participant's own labels. They cannot show that it reflects workload, because each STEW condition was recorded in a separate block, so recording block and workload coincide.

\begin{table}[!t]
\centering
\footnotesize
\setlength{\tabcolsep}{2.5pt}
\caption{Within-session results on STEW (47 participants). The first row gives population-head accuracy and the other rows the participant-level mean change in accuracy. Full results with 95\,\% CIs and permutation tests are in Supplementary Table S10.}\label{tab:stew}
\begin{tabular}{>{\raggedright\arraybackslash}p{0.34\linewidth}cccc}
\toprule
\textbf{Store} & \textbf{LaBraM} & \textbf{Rand. LaBraM} & \textbf{REVE} & \textbf{Band p.} \\
\midrule
Baseline accuracy & 0.678 & 0.601 & 0.815 & 0.787 \\
\rowcolor{rowshade}True labels (oracle) & +0.115 & +0.085 & +0.067 & +0.110 \\
Temporally disjoint$^{a}$ & +0.103 & +0.094 & +0.059 & +0.097 \\
\rowcolor{rowshade}Permuted labels & $-$0.027 & $-$0.031 & $-$0.010 & $-$0.019 \\
Other participant & $-$0.051 & $-$0.042 & $-$0.003 & $-$0.022 \\
\rowcolor{rowshade}Population store & $-$0.017 & $-$0.030 & $-$0.002 & $-$0.001 \\
Predicted labels, nested $\tau$ & $-$0.012 & $-$0.013 & +0.019 & +0.022 \\
\bottomrule
\multicolumn{5}{l}{\scriptsize $^{a}$ Relative to the matched block-split baseline. LaBraM and REVE are standardised.}
\end{tabular}
\end{table}

Self-labelled stores reproduced little of this. With nested $\tau$, the predicted-label store changed accuracy by $-$0.012 for LaBraM, +0.019 [95\,\% CI +0.008, +0.030] for REVE, $-$0.013 for random-init LaBraM and +0.022 [+0.011, +0.032] for band power. The self-assigned labels were no more accurate than the head that produced them (68, 82 and 79\,\% for LaBraM, REVE and band power). A stricter gate improved retained labels only by discarding most of the store. At $\tau$ = 0.9, 82\,\% of retained LaBraM labels were correct, but only 13\,\% of candidates were kept. With fixed thresholds over all 47 participants (exploratory), gains were at most +0.020 for REVE and +0.025 for band power, each under a third of the oracle gain, and LaBraM lost accuracy as the threshold rose. Label and error diagnostics are in Supplementary Section S-III and Table S8. Replacing the linear head with regularised logistic regression or an RBF support-vector machine changed accuracy by at most 2.2 points (Supplementary Table S1), so the conclusions do not rest on a weak head. Representation mattered more than head capacity. With the logistic-regression head, REVE exceeded band power by 4.5 points, band power exceeded LaBraM by about ten, and pretrained LaBraM exceeded its random-init counterpart by about nine. Within-session STEW embeddings were structured first by participant and then by recording (Supplementary Table S2).

\section{Across-Session Retrieval}\label{sec:cog}
\begin{figure*}[!t]
\centering
\includegraphics[width=\textwidth]{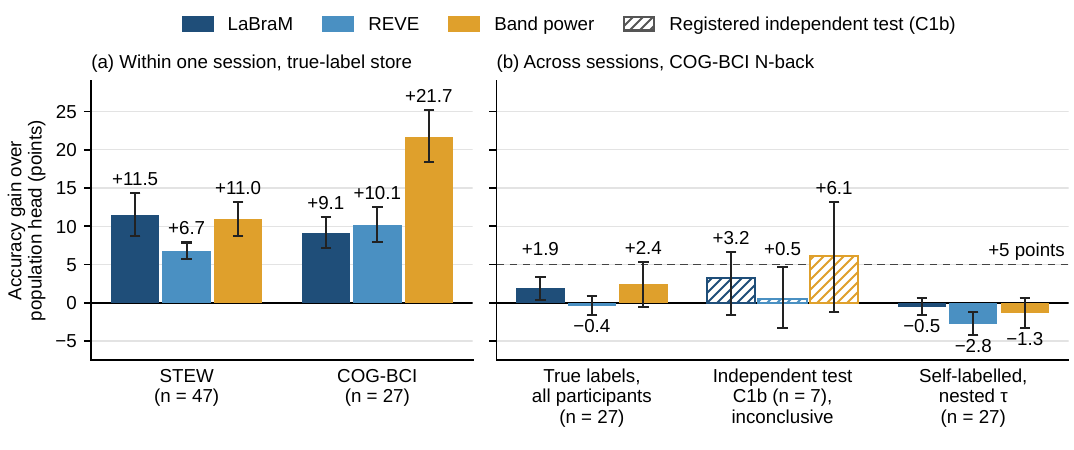}
\caption{Accuracy gain over the population head in percentage points (participant-level means; whiskers are two-sided 95\,\% bootstrap CIs, not test outcomes). (a) Within one session, with a true-label store from the same session (STEW, $n$ = 47, and COG-BCI N-back, $n$ = 27). (b) Across sessions on COG-BCI N-back, with a true-label store of sessions 1 and 2 for all 27 participants and the seven of C1b, and the same store self-labelled (nested $\tau$). C1b (hatched) is the only independent registered test. The five-point practical-gain null hypothesis was not rejected for any representation after Holm correction. Dashed line: 5-point threshold.}\label{fig:gains}
\end{figure*}
\subsection{Calibration decays within a week}
A linear classifier calibrated on the first half of each session-1 block helped every representation within that session, but not a week later. N-back accuracy fell from 0.448 to 0.359 for LaBraM ($\Delta$ = $-$0.089 [$-$0.129, $-$0.048]), from 0.604 to 0.355 for REVE ($-$0.250 [$-$0.309, $-$0.191]) and from 0.773 to 0.382 for band power ($-$0.391 [$-$0.449, $-$0.330]). On session 2 no calibrated classifier beat the population head (differences $-$0.029 to $-$0.011, all intervals including zero, Supplementary Tables S11a and S11b). Each N-back level was recorded in one block per session, so within-session accuracy may partly reflect block identity, as on STEW.

\subsection{A true-labelled historical store gives at most small gains}\label{sec:gain}
Within-session oracle retrieval on COG-BCI session~3 (Table~\ref{tab:cog}, Fig.~\ref{fig:gains}) reproduced the STEW result (+0.091 to +0.217 on N-back). Across sessions, the registered test on the seven unseen participants (C1b) was inconclusive for all three representations, with LaBraM at $\Delta$ = +0.032 (one-sided upper bound +0.064, 6 of 7 improved, Holm-adjusted $p$ = .72), REVE at +0.005 (+0.040, 3 of 7, $p$ = .16) and band power at +0.061 (+0.120, 5 of 7, $p$ = .72), the last resting largely on two participants (+0.19 and +0.17). REVE's bound is below five points, but its exact test did not reject even before Holm correction ($p$ = .055). On all 27 participants, the store from sessions 1 and 2 changed N-back accuracy by +0.019 [+0.004, +0.034] for LaBraM (18 of 27 improved, one unchanged), $-$0.004 [$-$0.016, +0.009] for REVE and +0.024 [$-$0.006, +0.053] for band power. The one-sided upper bounds were +0.031, +0.007 and +0.047, and all lay below the post hoc five-point margin (Holm-adjusted $p$ = .0004, $<$ .0001 and .044). The band-power result is borderline, because without the eight participants who had an interrupted session its bound is +0.054 and the test does not reject ($p$ = .092).

The conclusion depends on the margin for two of the three representations (Supplementary Table S18). For REVE, the test also rejected at margins of two and three points ($p$ = .002 and $<$ .001). For LaBraM and band power, it rejected at five and seven points but not at two ($p$ = .87 for both) or three ($p$ = .16 and .34). The smallest margins rejected were 1.1 points for REVE, 3.5 for LaBraM and 4.95 for band power, so the band-power result holds at five points only narrowly. No representation showed statistically supported evidence of an N-back gain larger than two points, although the band-power estimate was +2.4 points. C1b was inconclusive at all four margins.

\begin{table*}[!t]
\centering
\footnotesize
\setlength{\tabcolsep}{4pt}
\caption{Session-3 results on COG-BCI (27 participants). Participant-level mean accuracy, with the paired change from the population baseline in parentheses. The within-session store uses true labels from the other half of session 3, cross-session stores use sessions 1 and 2. MATB levels differ in task configuration as well as workload and all MATB results are exploratory. Within-session changes are relative to the population head on the query half of session 3 (N-back 0.368, 0.397 and 0.395). Chance is 0.33. Full results, controls and CIs are in Supplementary Table S12.}\label{tab:cog}
\begin{tabular}{lcccccc}
\toprule
& \multicolumn{3}{c}{\textbf{N-back}} & \multicolumn{3}{c}{\textbf{MATB}} \\
\cmidrule(lr){2-4}\cmidrule(lr){5-7}
\textbf{Condition} & \textbf{LaBraM} & \textbf{REVE} & \textbf{Band power} & \textbf{LaBraM} & \textbf{REVE} & \textbf{Band power} \\
\midrule
Population baseline & 0.365 & 0.398 & 0.394 & 0.531 & 0.527 & 0.509 \\
\rowcolor{rowshade}Within-session oracle & 0.459 (+0.091) & 0.498 (+0.101) & 0.611 (+0.217) & 0.559 (+0.028) & 0.567 (+0.039) & 0.653 (+0.144) \\
Cross-session oracle & 0.384 (+0.019) & 0.394 ($-$0.004) & 0.418 (+0.024) & 0.540 (+0.009) & 0.547 (+0.019) & 0.555 (+0.046) \\
\rowcolor{rowshade}Predicted labels, nested $\tau$ & 0.360 ($-$0.005) & 0.370 ($-$0.028) & 0.381 ($-$0.013) & 0.501 ($-$0.031) & 0.514 ($-$0.013) & 0.489 ($-$0.020) \\
\bottomrule
\end{tabular}
\end{table*}

The self-labelled store did not help ($-$0.005, $-$0.028 [$-$0.043, $-$0.013] and $-$0.013). A store of session 1 only gave smaller effects (+0.004, $-$0.004 and +0.012), and session-permuted labels, other-participant and population stores gave none ($-$0.013 to $-$0.002). Retrieval alone, without the head, was close to the population baseline for LaBraM and band power and below it for REVE. The small LaBraM gain therefore depends on the participant's own correctly labelled history, but the labels of earlier-session neighbours carry little workload information.

MATB behaved differently. Calibration decayed as on N-back (by 9.5, 17.9 and 34.1 points), but the cross-session store helped more, by +0.009 [$-$0.001, +0.019] for LaBraM, +0.019 [+0.008, +0.030] for REVE and +0.046 [+0.024, +0.067] for band power, the largest cross-session effect in the study, with an interval that includes the five-point threshold. Self-labelled MATB stores reduced accuracy for every representation.

\subsection{Retrieved neighbours reflect recording session}
\begin{figure*}[!t]
\centering
\includegraphics[width=\textwidth]{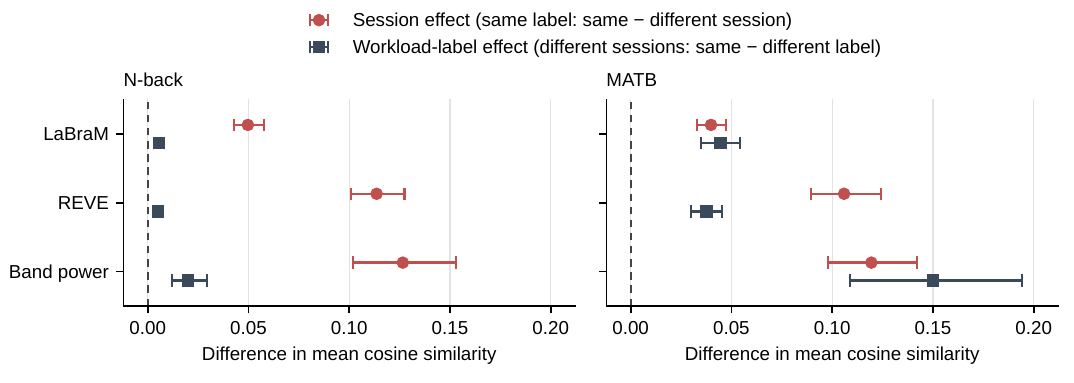}
\caption{Session structure versus workload-label structure in the similarity space (COG-BCI, 27 participants). The session effect is the mean cosine similarity of same-label pairs from the same session minus that of same-label pairs from different sessions. The workload-label effect is the similarity of same-label minus different-label pairs, both across sessions. Points show participant-level means, with whiskers for 95\,\% bootstrap CIs, and the dashed line marks zero. Pair-type similarities are in Supplementary Table S3.}\label{fig:sim}
\end{figure*}
\begin{table}[!t]
\centering
\footnotesize
\setlength{\tabcolsep}{4pt}
\caption{Neighbour diagnostics (27 participants). The left columns give the share of top-5 neighbours from the query session in a mixed store, where that session supplies 19\,\% (N-back) or 20\,\% (MATB) of entries. The right columns give the share of cross-session neighbours with the query's label (chance 0.33). Full results are in Supplementary Table S13.}\label{tab:nn}
\begin{tabular}{lcccc}
\toprule
& \multicolumn{2}{c}{\textbf{From query session}} & \multicolumn{2}{c}{\textbf{Cross-session match}} \\
\cmidrule(lr){2-3}\cmidrule(lr){4-5}
\textbf{Representation} & N-back & MATB & N-back & MATB \\
\midrule
LaBraM & 0.33 & 0.31 & 0.36 & 0.44 \\
\rowcolor{rowshade}REVE & 0.60 & 0.60 & 0.35 & 0.45 \\
Band power & 0.84 & 0.84 & 0.39 & 0.51 \\
\bottomrule
\end{tabular}
\end{table}
Table~\ref{tab:nn} shows what retrieval returns. In the mixed N-back store, the query session supplied 19\,\% of entries but 33, 60 and 84\,\% of the top-5 neighbours for LaBraM, REVE and band power, over-representations of 1.7, 3.1 and 4.4 times. The primary store holds no same-session epochs, so its result is governed by the second quantity. Earlier-session neighbours matched the query's N-back label at 0.360, 0.349 and 0.391, barely above the chance rate of 0.333, whereas within-session agreement was 0.416 to 0.634. The pairwise similarities agree (Fig.~\ref{fig:sim}). Workload information is present, since same-label cross-session pairs were more similar than different-label pairs for 74--85\,\% of participants, but it is weak. At a fixed label, same-session pairs exceeded cross-session pairs by +0.050, +0.114 and +0.127, which is 6 to 22 times the cross-session label contrast (+0.006, +0.005 and +0.020). The pattern also held in the seven C1b participants, who were not used in development. For every representation and in every one of them, the query session was over-represented in the mixed store (mean share 0.33, 0.45 and 0.77 against an expected 0.19) and the session effect exceeded the label contrast (exact one-sided $p$ = .008 for each test, post hoc). On MATB the label contrast (+0.045, +0.038 and +0.150) was as large as or larger than the session effect for LaBraM and band power, and earlier-session neighbours matched the label more often (0.44 to 0.51). The store tended to help more where the label, rather than the session, shaped the neighbourhoods. Because the MATB label also encodes task configuration, this does not show that workload itself is retrieved more reliably.

\subsection{Retrieval among cross-session alternatives}\label{sec:align}
\begin{table*}[!t]
\centering
\footnotesize
\setlength{\tabcolsep}{3.5pt}
\caption{Retrieval among cross-session alternatives on COG-BCI N-back (session-3 queries, 27 participants). The first row gives population-head accuracy and every other row the change in accuracy relative to the head named in parentheses. Columns 2--4 classify what each method needs at deployment. Bold marks changes whose 95\,\% bootstrap CI excludes zero. ``Whole session'' methods are transductive. The row for the oracle store of sessions 1+2 is the registered full-sample analysis for LaBraM, REVE and band power, which is not independent confirmation. All other results are exploratory. The registered independent test (C1b, seven participants) is reported in Fig.~\ref{fig:gains} and Section~\ref{sec:gain}. MATB results and CIs are in Supplementary Table S17.}\label{tab:compare}
\begin{tabular}{lllccccc}
\toprule
\textbf{Method} & \textbf{Labels} & \textbf{Target-session data} & \textbf{Causal} & \textbf{LaBraM} & \textbf{REVE} & \textbf{Band power} & \textbf{Riemannian} \\
\midrule
Population head (accuracy) & None & None & Yes & 0.365 & 0.398 & 0.394 & 0.362 \\
\addlinespace[2pt]
\multicolumn{8}{l}{\textit{Personal history (vs population head)}} \\
Self-labelled store & None & None & Yes & $-$0.005 & \textbf{$-$0.028} & $-$0.013 & -- \\
\rowcolor{rowshade}Oracle store, sessions 1+2 & Earlier sessions & None & Yes & \textbf{+0.019} & $-$0.004 & +0.024 & +0.012 \\
Subject-specific head & Earlier sessions & None & Yes & +0.015 & +0.004 & +0.032 & -- \\
\addlinespace[2pt]
\multicolumn{8}{l}{\textit{Label-free alignment (vs population head)}} \\
Causal running-mean centring & None & Stream so far & Yes & \textbf{+0.030} & \textbf{+0.040} & \textbf{+0.034} & -- \\
\rowcolor{rowshade}Per-session centring & None & Whole session & No & \textbf{+0.022} & \textbf{+0.050} & \textbf{+0.045} & -- \\
CORAL & None & Whole session & No & +0.006 & +0.008 & $-$0.002 & -- \\
\rowcolor{rowshade}Euclidean alignment & None & Whole session & No & -- & -- & +0.000 & -- \\
Riemannian re-centring & None & Whole session & No & -- & -- & -- & +0.020 \\
\addlinespace[2pt]
\multicolumn{8}{l}{\textit{Oracle store after alignment (vs the aligned head)}} \\
After centring & Earlier sessions & Whole session & No & +0.009 & $-$0.014 & \textbf{+0.047} & -- \\
\rowcolor{rowshade}After CORAL & Earlier sessions & Whole session & No & +0.012 & \textbf{$-$0.017} & \textbf{+0.048} & -- \\
After Euclidean alignment & Earlier sessions & Whole session & No & -- & -- & +0.025 & -- \\
\rowcolor{rowshade}After Riemannian re-centring & Earlier sessions & Whole session & No & -- & -- & -- & \textbf{+0.039} \\
\addlinespace[2pt]
\multicolumn{8}{l}{\textit{Same-session oracle reference (vs population head, within-session queries)}} \\
Within-session oracle store & Target session & Target session & Yes & \textbf{+0.091} & \textbf{+0.101} & \textbf{+0.217} & -- \\
\bottomrule
\end{tabular}
\end{table*}
Table~\ref{tab:compare} places retrieval among established cross-session alternatives under the same protocol and classifies each by what it needs at deployment. Per-session centring subtracts each participant-session's mean from head-training data, store and queries. CORAL also whitens each session and recolours it to the training covariance \cite{sun2016}. Euclidean alignment whitens the raw signal of each session before band power is computed \cite{he2020}, and Riemannian re-centring moves each session's spatial covariance matrices to the identity before a tangent-space classifier \cite{zanini2018}. All four are transductive, using the whole query session but no labels. A causal running mean with a 60-epoch warm-up, scored on matched post-warm-up epochs, is the deployable form of centring.

For the population head on N-back, per-session centring gained +0.022 to +0.050 and the causal running mean +0.030 to +0.040 on its post-warm-up epochs, whereas CORAL and Euclidean alignment gave no reliable gain. The Riemannian tangent-space classifier reached 0.362, below band power ($-$0.032 [$-$0.060, $-$0.008]), and re-centring added +0.020. Centring also cut the same-session neighbour share for REVE from 0.60 to 0.28 and for band power from 0.84 to 0.44, but no alignment produced a statistically supported positive oracle-retrieval gain for either foundation model. LaBraM's positive estimates after centring and CORAL (+0.009 and +0.012) had intervals that included zero, and REVE's were negative. Cross-session label agreement stayed near chance for both (0.36 and 0.35 after centring). Retrieval did help the spectral and covariance features once their session offsets were removed, by +0.047 [+0.023, +0.071] and +0.048 for band power after centring or CORAL and +0.039 [+0.020, +0.057] for the re-centred tangent space. These gains are below the five-point threshold, although centring with per-dimension scaling raised the band-power gain to +0.056 [+0.033, +0.080] (Supplementary Table S4). Without alignment, covariance features were the most session-dominated, with about 99\,\% of mixed-store neighbours drawn from the query session (87\,\% after re-centring), and Euclidean alignment raised the band-power share from 84 to 98.5\,\%. On MATB (exploratory), per-session centring gave the largest head gains (up to +0.117 for band power), Riemannian re-centring improved the tangent-space head by +0.075 [+0.038, +0.112], and a store on top of it added +0.056 [+0.039, +0.073] (Supplementary Table S17).

Simulated in time order over the three sessions from an empty store, the sequential write-back loop ended with only 33--51\,\% correct stored labels at $\tau$ = 0.5 and fell below the population baseline in every representation--task cell ($-$0.047 to $-$0.020). Stricter thresholds brought only LaBraM on N-back near the baseline, by keeping very few entries. At $\tau$ = 0.8, accuracy fell further in four of the other five cells and remained 3.5 points below the baseline in the fifth, REVE on N-back. Given true labels, the same loop improved accuracy by +0.029 to +0.207. Finally, varying $k$ from 1 to 50 changed the cross-session oracle effect by at most 2.1 points, and cosine weighting, smoothing and the class-prior correction by at most 0.007. The product-of-experts fusion is not universally optimal, because within a session band-power retrieval was better with the prior alone than after fusion. Across sessions, however, the prior alone was clearly below the population head in three of six cells and close to it in the others, so the fusion rule does not appear to be the main limitation (Supplementary Section S-IV, Tables S4--S7 and S14).

\section{Discussion}
These results go beyond restating that EEG shifts between sessions. Two explanations for the failure need separating, namely neighbourhoods dominated by session and representations that hold too little workload information. The population heads were only 3 to 7 points above chance on N-back, so the second cannot be dismissed. A post hoc comparison shows that neither is sufficient alone (Supplementary Table S19). Centring cut the same-session neighbour share of REVE from 0.60 to 0.28 without clearly raising its cross-session label match (+0.005 [$-$0.001, +0.011]), so session dominance was not the only limit. Yet the centred REVE head was 11.5 points above chance and its retrieved neighbours alone only 3.3 (difference 8.2 [4.3, 12.0]), so workload information was present that did not organise the neighbourhoods. LaBraM showed no clear gap of this kind, and weak workload information may suffice to explain its result. For band power, centring raised the label match (+0.044 [+0.026, +0.063]) and the store then helped.

Under the retrieval rules examined, the cross-session results are more consistent with limitations in the representation space than with the retrieval rule itself. A subject-specific head retrained on sessions 1 and 2 did not clearly improve session-3 N-back accuracy either (+0.004 to +0.032, all intervals including zero, Supplementary Table S12), and changing the retrieval rule moved the effect by at most 2.1 points. REVE was pretrained on about 24 times more data than LaBraM and gave the strongest population classifier on STEW, yet it drew 60\,\% of its neighbours from the query session against 33\,\% for LaBraM. Band power, which has no learned parameters, showed the strongest session over-representation (84\,\%) while retaining slightly more cross-session workload information. Preserving workload-related similarity across sessions therefore appears to matter more than model scale.

The alignment comparison helps to localise the problem, and its methods are not competing deployable solutions, because the effective forms are transductive and oracle stores assume labels a deployed system lacks. Among the four alignment families, only centring reliably helped the N-back population head.

For adaptive cognitive systems, the results identify a failure mode that accuracy alone does not reveal. A store whose neighbourhoods reflect recording conditions returns what looks like evidence about the user's state but is in fact evidence about the session, and a system acting on it could adapt task demands, feedback or automation on an incorrect estimate. The neighbour-composition diagnostic detects this failure before any adaptation is deployed.

Three implications follow for adaptive cognitive systems, each conditional on the representations and retrieval rule examined. First, session alignment should be evaluated before personalisation, since even causal running-mean centring improved the population classifier. Its N-back gain of 3.0 to 4.0 points needed no labels, which makes it a natural benchmark for a store that does. Second, a personal store cannot be assumed to label itself. Self-assigned labels were no more accurate than the head that produced them, and the sequential loop degraded performance, so a useful store needs a label source independent of the system's predictions. Third, retrieval should be evaluated by what it returns, not only by accuracy. Across sessions, the two foundation models did not clearly outperform band power, so their cost is justified only if they provide session invariance beyond conventional features. The contribution of this study is therefore diagnostic. It does not lie in discovering session variability, but in characterising how retrieval-based personalisation fails under it. The study does not establish which adaptation method performs best.

\textit{Limitations.} First, the only registered independent test, on seven participants, was inconclusive. It can reject only if nearly all fall below the threshold, and its power under a true effect of zero, estimated from development data before registration, was 0.97 for LaBraM, above 0.99 for REVE and 0.56 for band power. The between-participant SDs observed in C1b were larger than assumed (0.062, 0.058 and 0.106 against 0.031, 0.018 and 0.069), so its actual power was lower. The full-sample test is not independent confirmation, because 20 of its 27 participants informed development, and excluding the eight participants with an interrupted session removes its band-power rejection. Second, only one retrieval design was tested, namely cosine top-$k$ retrieval with a count prior and product-of-experts fusion, so the result does not extend to learned or end-to-end retrieval. Third, the two foundation models were not fine-tuned, and Euclidean alignment was not applied to their input, which would differ from their pretraining distribution. Optimal-transport adaptation, which improved cross-session MATB classification on the same dataset \cite{demirezen2026}, was not evaluated, so the comparison does not identify the best available adaptation method. Fourth, the sources of session information, such as electrode placement and impedance or day-to-day physiological change, were not separated. Fifth, the three-class N-back heads were weak, and the sequential simulation was simplified. Finally, the framework was designed by the authors, and the five-point threshold was fixed after 20 IDs were seen. A reader who regards two or three points as useful should treat the LaBraM and band-power results as inconclusive. Supplementary Table S15 records when each analysis was specified.

\section{Conclusion}
Within a session, retrieval improved workload classification when the store held true labels, and the gain depended on participant-specific label information rather than temporal proximity. With the system's own labels it shrank to at most about two points (RQ1). Across sessions, the registered test on seven unseen participants was inconclusive. On all 27 participants, 20 of them used in development, a true-labelled store from two earlier sessions changed three-class N-back accuracy by $-$0.4 to +2.4 points, and upper bounds stayed below the post hoc five-point margin, narrowly for band power (RQ2). At margins of two and three points, only the REVE result held. These results provide no compelling evidence of a practically useful cross-session gain for the representations, retrieval rule and datasets examined, but do not show that retrieval is ineffective in general. Earlier-session neighbours matched the query's task-demand level only slightly above chance, and when the query's own session was in the store, neighbours came disproportionately from it. Centring and CORAL reduced this bias, Riemannian re-centring barely did and Euclidean alignment increased it, but after alignment only spectral and covariance features showed positive N-back oracle-retrieval gains with 95\,\% confidence intervals excluding zero. The findings therefore motivate representations for retrieval-augmented EEG personalisation that are both task-discriminative and session-invariant, and a label source independent of the system itself. Future work will examine whether supervised metric learning and contrastive objectives, combined with causal alignment, can improve cross-session neighbourhood consistency while preserving workload information. It will also investigate reliable label acquisition, memory updates that track the source of each stored label, and contextual information available at deployment, such as electrode placement, impedance and environmental conditions, to support robust longitudinal personalisation in passive brain--computer interfaces.

\section*{Data and Code Availability}
STEW \cite{lim2018} and COG-BCI \cite{hinss2023} are publicly available. The COG-BCI analyses use version~4 (\url{https://doi.org/10.5281/zenodo.7413650}) and the 27 unique participants listed in Supplementary Table S16. The analysis plan, confirmatory code and archive hashes are registered at \url{https://osf.io/2ravh} and \url{https://osf.io/t8xnf}. The analysis code, split schedules and per-participant results are available at \url{https://github.com/dasc13/rap-cross-session-workload}.

\section*{Acknowledgment}
Claude (Anthropic) \cite{claude2026} was used to draft and edit the text of this article and its supplementary material, to assist with the analysis and plotting code, to prepare figures, to assist with literature discovery, and to convert and format the manuscript in LaTeX. All reported results were obtained by executing the documented code on the public datasets; no data, measurements or results were generated or altered by the AI system. The authors conceived the study, made all analytical decisions and interpretations, reviewed and revised all AI-assisted output, and take full responsibility for the work.

\end{document}